\documentclass[sigconf,10pt]{acmart}
\usepackage{algorithm}
\usepackage{algpseudocode}
\makeatletter
\providecommand{\@LN@col}[1]{}
\providecommand{\@LN}[2]{}
\makeatother
\usepackage{tikz}
\usetikzlibrary{arrows.meta,patterns}
\definecolor{conceptInk}{HTML}{243746}
\definecolor{conceptBlue}{HTML}{DCEAF6}
\definecolor{conceptBlueEdge}{HTML}{3E739E}
\definecolor{conceptOrange}{HTML}{F8E5CE}
\definecolor{conceptOrangeEdge}{HTML}{AA6A2E}
\definecolor{conceptGreen}{HTML}{DDEEE8}
\definecolor{conceptGreenEdge}{HTML}{327565}
\definecolor{conceptRed}{HTML}{A74949}
\tikzset{
  concept/.style={font=\sffamily\scriptsize,draw=conceptInk,text=conceptInk,
    line width=.5pt,>=Latex},
  cbox/.style={draw=conceptBlueEdge,fill=conceptBlue,minimum width=.63cm,
    minimum height=.40cm,inner sep=1pt},
  cfinal/.style={cbox,draw=conceptGreenEdge,fill=conceptGreen},
  cflow/.style={->,draw=conceptInk,line width=.6pt},
  cdraft/.style={->,draw=conceptOrangeEdge,dashed,line width=.7pt},
  ctitle/.style={font=\sffamily\scriptsize\bfseries},
  cnote/.style={font=\sffamily\tiny,text=conceptInk}
}

\setcopyright{none}
\renewcommand\footnotetextcopyrightpermission[1]{}

\begin{document}
\title{LOON: Efficient Self-Speculative Decoding for Looped Language Models on Mobile NPUs}

\author{Zhe Dong}
\affiliation{\institution{Tsinghua University}\city{Beijing}\country{China}}
\email{dong-z22@mails.tsinghua.edu.cn}

\author{Guanyu Cai}
\affiliation{\institution{Tsinghua University}\city{Beijing}\country{China}}
\email{caigy25@mails.tsinghua.edu.cn}

\author{Jiliang Wang}
\affiliation{\institution{Tsinghua University}\city{Beijing}\country{China}}
\email{jiliangwang@tsinghua.edu.cn}
\renewcommand{\shortauthors}{Dong, Cai, and Wang}

\begin{abstract}
Looped language models reuse weights across rounds, allowing deeper computation to improve reasoning within a fixed weight memory budget. This makes them attractive for smartphones. Sharing weights saves parameters, but generating each token still requires multiple sequential rounds of computation, slowing autoregressive decoding.
We use self-speculative decoding on mobile NPUs to accelerate generation. Cross-round methods let a draft token start its first round while an earlier token advances through later rounds. This exposes parallelism within a decoding step, but existing methods struggle to exploit it fully on mobile NPUs. Tokens ready in the same step can share projection weights across rounds, but small batches can finish computing before the next weight block is ready. Even at the same batch size, attention becomes more expensive when tokens span more rounds and must read more distinct histories. At the output head, spare matrix rows offer a way to check drafts early and avoid further work on an incorrect continuation.
We present LOON, a training-free inference system that accelerates self-speculative decoding for looped language models on mobile NPUs. StepPack batches projections by step to share weights. Its pipeline transfers and prepares the next block while the NPU multiplies the current one. RoundKV groups queries by round and writes KV entries in the attention kernel's native layout for direct reads. TileCheck uses spare rows in the output projection to check intermediate drafts and correct errors early.
We evaluate all 27 combinations of three commercial phones, three looped models, and three benchmarks. Under the same speculative strategy, LOON delivers $1.31$--$3.94\times$ the decode throughput of the fastest baseline in each configuration, with no statistically significant accuracy loss and lower estimated energy per request.
\end{abstract}
\maketitle
\pagestyle{plain}
\thispagestyle{plain}

\section{Introduction}

Recently, looped Transformers have drawn interest as a way to increase the effective depth of language models by reusing the same layers across multiple rounds. Both Z.ai's GLM-5.4~\cite{glm} and Thinking Machines Lab's Inkling~2 Mini~\cite{inkling2mini} use this architecture. According to media reports, OpenAI's Astra also uses recurrent depth~\cite{astra_report}. This design is attractive on phones, where model weights share limited memory with applications and the inference state. Ouro provides a concrete example, with compact looped models that outperform conventional language models of comparable size on reasoning benchmarks~\cite{ouro}. MobileLLM also finds that reusing layers can improve accuracy at a fixed parameter count~\cite{mobilellm}. This saves weight memory, but generating each token still requires several sequential passes through the shared layers. For example, Ouro generates 7.17 tokens per second with serial decoding on the Xiaomi~14 NPU.

We use self-speculative decoding on mobile NPUs to accelerate generation. In WaveFront and LoopSpec, a draft token starts its first round while an earlier token advances through later rounds~\cite{wavefront,loopspec}. CopyLoop proposes a block of draft tokens by finding a matching suffix in the available context and copying the tokens that follow that match. A shallow pass screens the block, and the surviving prefix advances as the next block enters~\cite{copyloop}. These cross-round schedules give the NPU several token positions to process in a single decoding step, even when the phone serves one request. Because the rounds share projection weights, the matrix engine can multiply all ready rows by the same weight tile. The number of ready rows tells us how much work the matrix engine can batch, but only partly explains how long the step takes.

Even at a fixed batch size, the cost of a step depends on which rounds its tokens occupy. When decoding GSM8K answers with Ouro-1.4B on Xiaomi~14, we observed eight-row batches spanning two rounds and others spanning all four. In a controlled experiment, spreading eight rows evenly across four rounds instead of one left projection time nearly unchanged but almost quadrupled attention time. The eight rows can share one projection weight tile regardless of their rounds. With so few rows, however, the matrix engine can finish multiplying the current tile before the next is ready. Attention must read a separate KV history for each active round, and the baseline repacks each history tile as it reads it.

A faster decoding step can still advance candidates that will later be discarded. When a later round overturns a candidate that passed shallow screening, the decoder loses the work already spent on its successors. An intermediate check could catch the error sooner, but it requires passing an intermediate hidden state through the vocabulary projection. The predictions already due in a step often leave rows unused in the last tile of that projection. An intermediate check can occupy one of those rows to catch an error before the decoder spends more rounds on its successors.

We present \textbf{LOON} (\textbf{L}ooped-model \textbf{O}rchestration \textbf{O}n mobile \textbf{N}PUs), a training-free inference system that accelerates cross-round self-speculative decoding for looped language models on mobile NPUs. LOON groups tokens by step to share weights and by round to share attention history. Draft dependencies determine which predictions it checks.

\textbf{StepPack} stacks the token states ready in one decoding step into a matrix. Rows from several rounds can then reuse each projection weight block that the NPU brings on chip. For eligible small projections, StepPack also pipelines successive blocks. While the matrix engine multiplies the current block, the transfer engine fetches the next block and the vector unit prepares its weights.

At attention, \textbf{RoundKV} groups those same rows by round. It uses each token's round and position to write its keys and values directly in the layout the attention kernel expects. Later queries in the same round can then share a loaded history tile without repacking it. Each query attends only to its own valid prefix.

At the output head, \textbf{TileCheck} uses spare rows in the last tile of the vocabulary projection to check intermediate predictions. It starts with the earliest eligible draft that already has dependent tokens in flight. On a mismatch, the decoder replaces the draft token and discards its dependent suffix before spending more rounds on it.

We implement LOON on Qualcomm Hexagon and evaluate all 27 combinations of three commercial phones, three looped models, and three benchmarks. Under the same speculative strategy, LOON delivers $1.31\times$--$3.94\times$ the decode throughput of the fastest competing backend in each configuration. We observe no statistically significant loss in task accuracy. In our energy measurements, LOON reduces estimated whole-phone energy per request relative to LOON-Base by 5.8\% on Xiaomi~14 and 4.4\% on OnePlus~15.

\section{Background and Motivation}
\label{sec:background}
\subsection{Looped Transformers and Autoregressive Decoding}
\label{sec:looped-models}

A looped language model repeatedly applies a shared Transformer stack to refine a token's hidden state. We use \emph{position} $i$ to index tokens, \emph{layer} $\ell$ to index layers within the shared stack, and \emph{round} $r$ to index repetitions of that stack. For a full-stack model with $L$ layers and $R$ rounds, a token traverses $LR$ layer applications while the recurrent weights occupy one $L$-layer stack. Ouro follows this organization and also supports learned early-exit decisions~\cite{ouro}. Models with a prelude, recurrent core, and coda repeat only their internal core~\cite{raven}. Our running example uses a fixed target depth of four rounds.

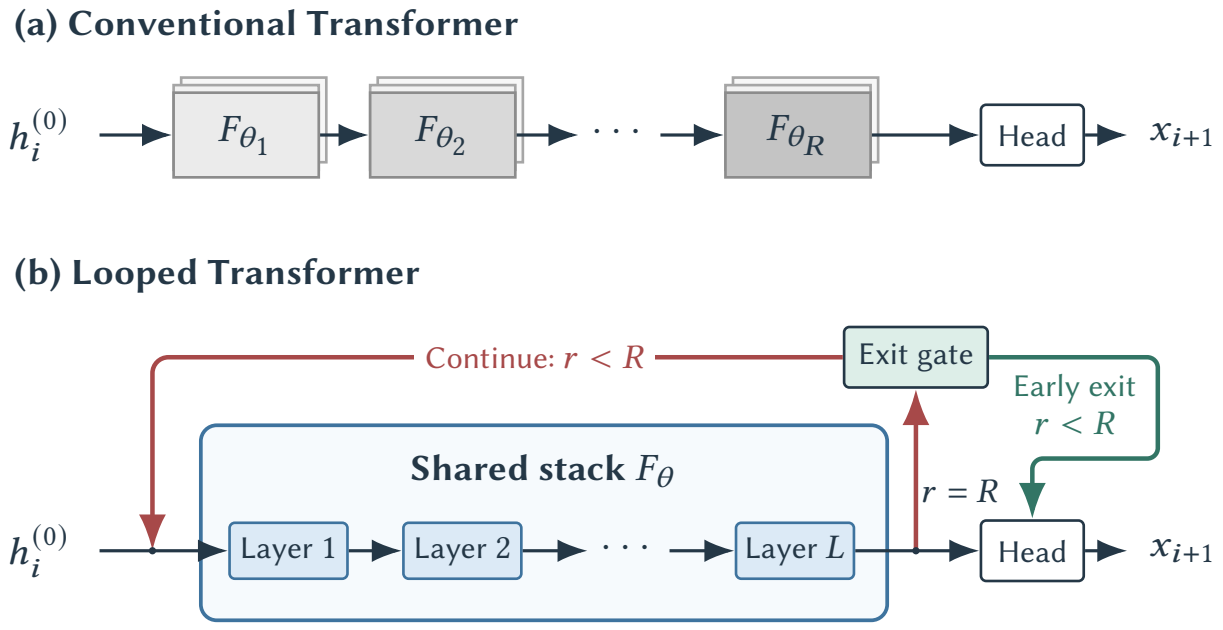
\begin{figure}[t]
    \centering
\begin{tikzpicture}[concept,x=1cm,y=1cm]
  \path[use as bounding box] (0,.35) rectangle (8.25,4.78);
  \tikzset{lmhead/.style={draw=conceptInk,fill=white,rounded corners=1pt,
    minimum width=.68cm,minimum height=.40cm,inner sep=1pt,cnote},
    corelayer/.style={draw=conceptBlueEdge,fill=conceptBlue,rounded corners=1pt,
    minimum width=.78cm,minimum height=.37cm,inner sep=1pt,cnote}}

  \node[ctitle,anchor=west] at (.06,4.49) {(a) Conventional Transformer};
  \node at (.36,3.77) {$h_i^{(0)}$};
  \foreach \j/\x/\shade in {1/1.72/8,2/3.02/15,R/5.37/23}{
    \draw[draw=black!35,fill=black!3] (\x-.43,3.59) rectangle (\x+.53,4.15);
    \draw[draw=black!35,fill=black!5] (\x-.48,3.54) rectangle (\x+.48,4.10);
    \node[draw=black!45,fill=black!\shade,minimum width=.96cm,minimum height=.56cm]
      (stack\j) at (\x,3.77) {$F_{\theta_{\j}}$};}
  \node[inner sep=2pt] (gap) at (4.19,3.77) {$\cdots$};
  \draw[cflow] (.75,3.77)--(stack1.west);
  \draw[cflow] (stack1.east)--(stack2.west);
  \draw[cflow] (stack2.east)--(gap.west);
  \draw[cflow] (gap.east)--(stackR.west);
  \node[lmhead] (headA) at (6.92,3.77) {Head};
  \draw[cflow] (stackR.east)--(headA.west);
  \draw[cflow] (headA.east)--(7.55,3.77);
  \node at (7.92,3.77) {$x_{i+1}$};

  \node[ctitle,anchor=west] at (.06,2.84) {(b) Looped Transformer};
  \draw[draw=conceptBlueEdge,fill=conceptBlue!25,rounded corners=3pt,line width=.7pt]
    (1.42,.56) rectangle (5.96,1.85);
  \node[ctitle] at (3.69,1.55) {Shared stack $F_\theta$};
  \foreach \x/\lab in {2.00/1,3.15/2,5.35/L}{
    \node[corelayer] (layer\lab) at (\x,1.02) {Layer $\lab$};}
  \node[inner sep=2pt] (layersgap) at (4.25,1.02) {$\cdots$};
  \node at (.36,1.02) {$h_i^{(0)}$};
  \draw[cflow] (.75,1.02)--(layer1.west);
  \draw[cflow] (layer1.east)--(layer2.west);
  \draw[cflow] (layer2.east)--(layersgap.west);
  \draw[cflow] (layersgap.east)--(layerL.west);
  \node[lmhead] (headB) at (6.92,1.02) {Head};
  \draw[cflow] (layerL.east)--(headB.west);
  \node[cnote,fill=white,inner sep=1pt] at (6.44,1.42) {$r=R$};
  \draw[cflow] (headB.east)--(7.55,1.02);
  \node at (7.92,1.02) {$x_{i+1}$};
  \node[lmhead,fill=conceptGreen,minimum width=.95cm] (exitgate) at (6.15,2.30) {Exit gate};
  \draw[cflow,draw=conceptRed,line width=.85pt] (6.15,1.02)--(exitgate.south);
  \draw[cflow,draw=conceptRed,line width=.85pt,rounded corners=3pt]
    (exitgate.west)--(1.10,2.30)--(1.10,1.02);
  \node[cnote,fill=white,inner sep=2pt,text=conceptRed] at (3.63,2.30) {Continue: $r<R$};
  \draw[cflow,draw=conceptGreenEdge,line width=.85pt,rounded corners=2pt]
    (exitgate.east)--(7.75,2.30)--(7.75,1.63)--(6.92,1.63)--(headB.north);
  \node[cnote,text=conceptGreenEdge,align=center] at (7.20,1.99) {Early exit\\$r<R$};
  \fill[conceptInk] (1.10,1.02) circle (.024);
  \fill[conceptInk] (6.15,1.02) circle (.024);
\end{tikzpicture}
    \caption{Distinct versus shared weights at matched effective depth. A conventional model uses $R$ distinct stacks; a looped model reuses one $L$-layer stack for $R$ rounds. The exit gate can send an intermediate-round state to the output head or continue recurrence~\cite{ouro}.}
    \label{fig:looped-concept}
\end{figure}

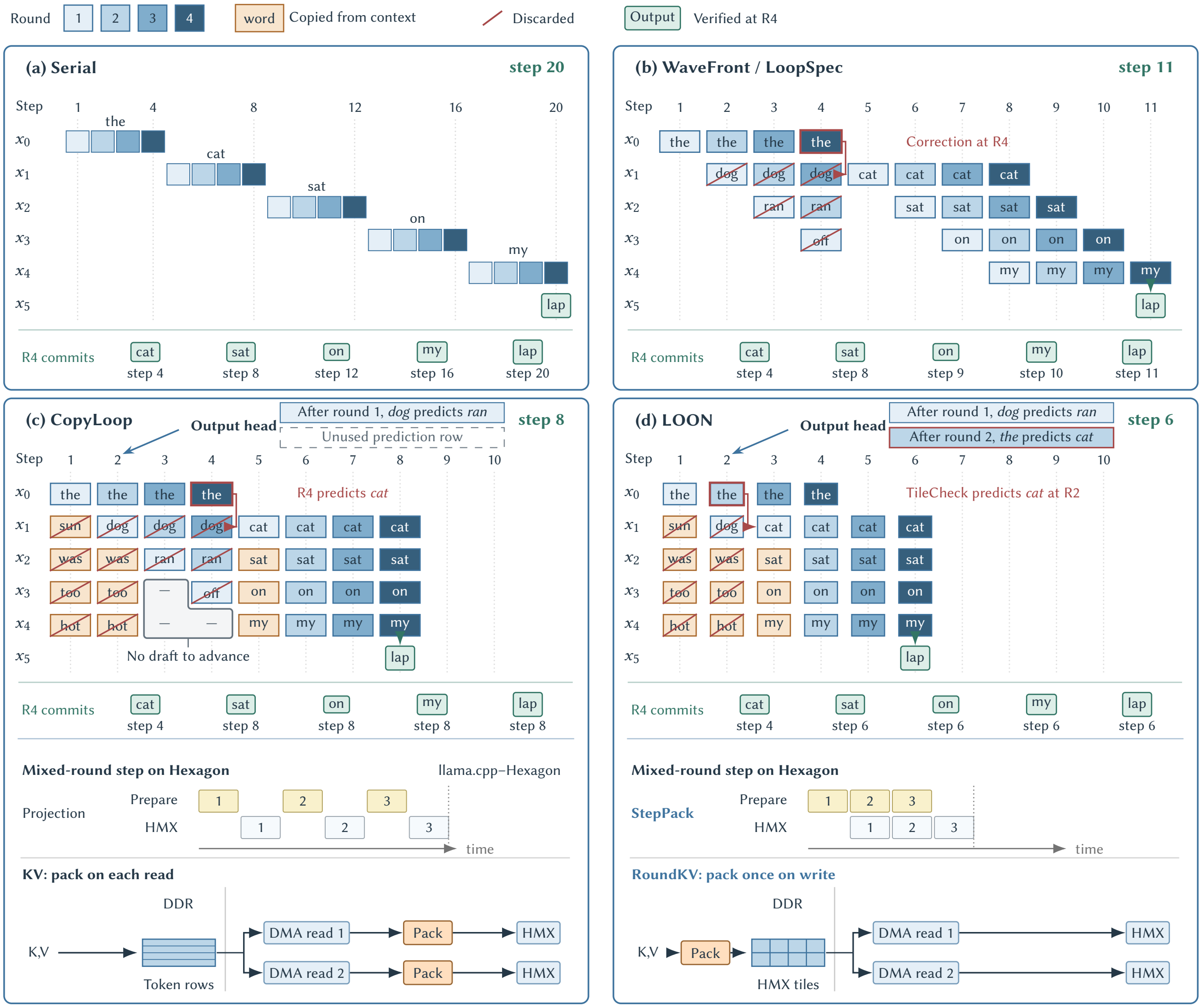
\begin{figure*}[!t]
    \centering
\begin{tikzpicture}[concept,x=1cm,y=1cm]
\definecolor{depth1}{HTML}{E5EFF7}
\definecolor{depth2}{HTML}{BCD6E8}
\definecolor{depth3}{HTML}{80ADCC}
\definecolor{depth4}{HTML}{365F7C}
\tikzset{lab/.style={font=\sffamily\tiny,align=center},
 detail/.style={font=\sffamily\tiny,anchor=west,inner sep=1pt},
 commit/.style={lab,draw=conceptGreenEdge,fill=conceptGreen,rounded corners=1pt,inner sep=2pt},
 panel/.style={draw=conceptBlueEdge,rounded corners=3pt,line width=.65pt},
 cell/.style={lab,minimum width=\cellwidth,minimum height=.30cm,inner sep=0pt,draw=conceptBlueEdge}}
\newcommand{\gridcell}[6]{
 \ifnum#3=4\def\ink{white}\else\def\ink{conceptInk}\fi
 \node[cell,fill=depth#3,text=\ink,#5] (#6) at ({.97+\dx*(#1-1)},{3.50-.46*#2}) {#4};}
\newcommand{\strikecell}[1]{\draw[conceptRed,line width=.60pt] (#1.south west)--(#1.north east);}
\newcommand{\tilejob}[4]{\draw[draw=#4!70!black,fill=#4!26,rounded corners=.65pt,line width=.35pt]
  (#1,#2) rectangle +(.55,.31) node[midway,lab] {#3};}
\tikzset{copied/.style={fill=conceptOrange,draw=conceptOrangeEdge}}
\node[detail] at (.08,5.23) {Round};
\foreach \r in {1,...,4}{\ifnum\r=4\def\ink{white}\else\def\ink{conceptInk}\fi
 \node[lab,draw=conceptBlueEdge,fill=depth\r,text=\ink,minimum width=.4cm] at (.56+.52*\r,5.23) {\r};}
\node[lab,copied] at (3.62,5.23) {word};\node[detail] at (3.99,5.23) {Copied from context};
\draw[conceptRed,line width=.7pt] (6.75,5.13)--(7.02,5.33);\node[detail] at (7.12,5.23) {Discarded};
\node[commit] at (9.13,5.23) {Output};\node[detail] at (9.66,5.23) {Verified at R4};
\foreach \mode/\xoff/\yoff/\title/\finish in
  {0/0/0/{(a) Serial}/20,1/8.54/0/{(b) WaveFront / LoopSpec}/11,
   2/0/-4.94/{(c) CopyLoop}/8,3/8.54/-4.94/{(d) LOON}/6}{
\begin{scope}[shift={(\xoff,\yoff)}]
 \def\dx{.66}\def\cellwidth{.56cm}
 \ifnum\mode=3\def\cellwidth{.46cm}\fi
 \ifnum\mode<2\def\bottom{.02}\else\def\bottom{-3.64}\fi
 \draw[panel] (.04,\bottom) rectangle (8.23,4.84);
 \node[ctitle,anchor=west] at (.22,4.52) {\title};
 \node[lab,anchor=east,text=conceptGreenEdge,font=\sffamily\scriptsize\bfseries] at (8.02,4.52) {step \finish};
 \node[detail] at (.16,3.98) {Step};
 \foreach \pos in {0,...,5}{\node[lab] at (.31,{3.50-.46*\pos}) {$x_{\pos}$};}
 \ifnum\mode=0
   \foreach \st in {1,4,8,12,16,20}{
     \node[lab] at ({1.07+.353*(\st-1)},3.98) {\st};
     \draw[black!14,densely dotted] ({1.07+.353*(\st-1)},3.81)--({1.07+.353*(\st-1)},.99);}
   \foreach \pos/\tok in {0/the,1/cat,2/sat,3/on,4/my}{
     \foreach \r in {1,...,4}{
       \draw[draw=conceptBlueEdge,fill=depth\r,line width=.35pt]
       ({.91+.353*(4*\pos+\r-1)},{3.35-.46*\pos}) rectangle +(.32,.30);}
     \node[lab,fill=white,inner sep=.4pt] at ({1.60+1.412*\pos},{3.79-.46*\pos}) {\tok};}
   \node[commit] at ({1.07+.353*19},1.20) {lap};
 \else
   \ifnum\mode=1\def\limit{11}\else\def\limit{10}\fi
   \foreach \st in {1,...,\limit}{\node[lab] at ({.97+\dx*(\st-1)},3.98) {\st};
     \draw[black!13,densely dotted] ({.97+\dx*(\st-1)},3.81)--({.97+\dx*(\st-1)},.99);}
   \ifnum\mode>1
     \draw[draw=conceptBlueEdge,line width=.65pt,-{Stealth[length=1.6mm,width=1.15mm]}]
       (2.49,4.40)--(1.70,4.06);
     \node[lab,anchor=west,font=\sffamily\tiny\bfseries] at (2.53,4.44) {Output head};
     \draw[draw=conceptBlueEdge,fill=depth1,line width=.4pt] (3.91,4.50) rectangle (7.05,4.78);
     \node[lab] at (5.48,4.64) {After round 1, \emph{dog} predicts \emph{ran}};
     \ifnum\mode=2
       \draw[draw=conceptInk!65,dashed,line width=.4pt] (3.91,4.15) rectangle (7.05,4.43);
       \node[lab,text=conceptInk!75] at (5.48,4.29) {Unused prediction row};
     \else
       \draw[draw=conceptRed,fill=depth2,line width=.6pt] (3.91,4.15) rectangle (7.05,4.43);
       \node[lab] at (5.48,4.29) {After round 2, \emph{the} predicts \emph{cat}};
     \fi
   \fi
   \foreach \r in {1,...,4}{\gridcell{\r}{0}{\r}{the}{}{seed\r}}
   \ifnum\mode=3\def\checkstep{2}\def\entry{3}\else\def\checkstep{4}\def\entry{5}\fi
   \pgfmathtruncatemacro{\oldrounds}{\checkstep-1}
   \foreach \r in {1,...,\oldrounds}{\gridcell{\r+1}{1}{\r}{dog}{}{old\r}\strikecell{old\r}}
   \ifnum\mode<3
     \foreach \st/\pos/\r/\tok in {3/2/1/ran,4/2/2/ran,4/3/1/off}{
       \gridcell{\st}{\pos}{\r}{\tok}{}{discarded}\strikecell{discarded}}
   \fi
   \ifnum\mode>1
     \foreach \st/\pos/\tok in {1/1/sun,1/2/was,1/3/too,1/4/hot,2/2/was,2/3/too,2/4/hot}{
       \gridcell{\st}{\pos}{1}{\tok}{copied}{rejected}\strikecell{rejected}}
   \fi
   \ifnum\mode=2
     \begin{scope}[shift={({.97+2*\dx},{3.50-.46*4})}]
       \draw[draw=conceptInk!70,fill=conceptInk!5,rounded corners=1.2pt,line width=.65pt]
         (-.29,-.18) -- ({\dx+.29},-.18) -- ({\dx+.29},.23) --
         ({\dx/2},.23) -- ({\dx/2},.64) -- (-.29,.64) -- cycle;
       \foreach \cx/\cy in {0/.46,0/0,\dx/0}
         \node[lab,text=conceptInk!85] at (\cx,\cy) {\textemdash};
       \draw[draw=conceptInk!70,line width=.5pt] ({\dx/2},-.18) -- ++(0,-.13)
         node[lab,below,inner sep=1pt] {No draft to advance};
     \end{scope}
   \fi
   \foreach \pos/\tok in {1/cat,2/sat,3/on,4/my}{
     \foreach \r in {1,...,4}{
       \ifnum\mode=1\pgfmathtruncatemacro{\st}{\entry+\r+\pos-2}
       \else\pgfmathtruncatemacro{\st}{\entry+\r-1}\fi
       \def\face{}\ifnum\mode>1\ifnum\pos>1\ifnum\r=1\def\face{copied}\fi\fi\fi
       \gridcell{\st}{\pos}{\r}{\tok}{\face}{ok\pos-\r}}}
   \draw[conceptRed,line width=.85pt] (seed\checkstep.south west) rectangle (seed\checkstep.north east);
   \draw[cflow,draw=conceptRed] (seed\checkstep.east)--++(.055,0) |- (ok1-1.west);
   \ifnum\mode=3
     \node[detail,text=conceptRed] at (4.10,3.50) {TileCheck predicts \emph{cat} at R2};
   \else
     \ifnum\mode=2
       \node[detail,text=conceptRed] at (4.10,3.50) {R4 predicts \emph{cat}};
     \else
       \node[detail,text=conceptRed] at (4.10,3.50) {Correction at R4};
     \fi
   \fi
   \node[commit] (lastword) at ({.97+\dx*(\finish-1)},1.20) {lap};
   \draw[cflow,draw=conceptGreenEdge] (ok4-4.south)--(lastword.north);
 \fi
 \draw[conceptGreenEdge!35] (.24,.86)--(8.01,.86);
 \node[detail,text=conceptGreenEdge] at (.24,.48) {R4 commits};
 \ifcase\mode
   \def\emissions{cat/4,sat/8,on/12,my/16,lap/20}
 \or
   \def\emissions{cat/4,sat/8,on/9,my/10,lap/11}
 \or
   \def\emissions{cat/4,sat/8,on/8,my/8,lap/8}
 \or
   \def\emissions{cat/4,sat/6,on/6,my/6,lap/6}
 \fi
 \foreach \tok/\st [count=\idx from 0] in \emissions{
   \node[commit] at ({2.02+1.34*\idx},.55) {\tok};
   \node[lab] at ({2.02+1.34*\idx},.23) {step \st};
 }
 \ifnum\mode>1
 \draw[conceptBlueEdge!40] (.23,.07)--(8.03,.07);
 \begin{scope}[yshift=-2.35cm]
 \node[detail,font=\sffamily\tiny\bfseries] at (.25,1.96) {Mixed-round step on Hexagon};
 \ifnum\mode=2
   \node[lab,anchor=east] at (7.97,1.96) {llama.cpp--Hexagon};
 \fi
 \ifnum\mode=2
   \node[detail] at (.25,1.36) {Projection};
   \def\stride{2}
 \else
   \node[detail,text=conceptBlueEdge,font=\sffamily\tiny\bfseries] at (.25,1.36) {StepPack};
   \def\stride{1}
 \fi
 \node[lab,anchor=east] at (2.60,1.55) {Prepare};
 \node[lab,anchor=east] at (2.60,1.18) {HMX};
 \foreach \j in {1,2,3}{
   \pgfmathsetmacro{\xp}{2.77+(\j-1)*.59*\stride}
   \pgfmathsetmacro{\xc}{\xp+.59}
   \tilejob{\xp}{1.39}{\j}{yellow!65!brown}
   \tilejob{\xc}{1.02}{\j}{conceptBlue}
 }
 \pgfmathsetmacro{\done}{2.77+(2*\stride+1)*.59+.55}
 \draw[black!45,densely dotted] (\done,1.76)--(\done,.88);
 \draw[black!55,->] (2.77,.88)--(6.39,.88) node[right,lab] {time};
 \draw[black!16] (.27,.75)--(7.97,.75);
 \tikzset{packop/.style={lab,draw=brown!80!black,fill=orange!25,rounded corners=1pt,
      minimum width=.68cm,minimum height=.33cm,inner sep=1pt},
      readop/.style={lab,draw=conceptBlueEdge!70,fill=depth1,rounded corners=1pt,
      minimum height=.31cm,inner xsep=2pt,inner ysep=0pt}}
 \ifnum\mode=2
   \node[detail,font=\sffamily\tiny\bfseries] at (.25,.50) {KV: pack on each read};
 \else
   \node[detail,font=\sffamily\tiny\bfseries,text=conceptBlueEdge] at (.25,.50) {RoundKV: pack once on write};
 \fi
 \draw[black!20] (3.14,.34)--(3.14,-1.12);
 \node[lab] at (2.48,.11) {DDR};
 \node[lab,anchor=west] (newkv) at (.25,-.58) {K,V};
 \ifnum\mode=2
   \draw[cflow] (newkv.east)--(1.91,-.58);
 \else
   \node[packop] (atwrite) at (1.33,-.58) {Pack};
   \draw[cflow] (newkv.east)--(atwrite.west);
   \draw[cflow] (atwrite.east)--(1.91,-.58);
 \fi
 \begin{scope}[shift={(1.98,-.77)}]
   \draw[fill=depth2,draw=conceptBlueEdge] (0,0) rectangle (1.02,.38);
   \ifnum\mode=2
     \foreach \y in {.095,.19,.285}{\draw[conceptBlueEdge,line width=.31pt] (0,\y)--(1.02,\y);}
   \else
     \draw[conceptBlueEdge,line width=.45pt] (0,.19)--(1.02,.19);
     \foreach \x in {.255,.51,.765}{\draw[conceptBlueEdge,line width=.45pt] (\x,0)--(\x,.38);}
   \fi
 \end{scope}
 \node[lab] at (2.49,-1.02) {\ifnum\mode=2 Token rows\else HMX tiles\fi};
 \draw[conceptInk] (3.02,-.58)--(3.40,-.58);
 \foreach \n/\y in {1/-.30,2/-.86}{
   \node[readop] (dma\n) at (4.28,\y) {DMA read \n};
   \node[readop] (hw\n) at (7.53,\y) {HMX};
   \draw[cflow] (3.40,-.58) |- (dma\n.west);
   \ifnum\mode=2
     \node[packop] (pack\n) at (5.98,\y) {Pack};
     \draw[cflow] (dma\n.east)--(pack\n.west);
     \draw[cflow] (pack\n.east)--(hw\n.west);
   \else
     \draw[cflow] (dma\n.east)--(hw\n.west);
   \fi
 }
\end{scope}
 \fi
\end{scope}}
\end{tikzpicture}
    \caption{Four decoding schedules for completing \emph{the} with \emph{cat sat on my lap}. The final token \emph{lap} is committed at step 20 with serial decoding (a), step 11 with WaveFront/LoopSpec (b), and step 8 with CopyLoop (c), which advances a copied continuation as a block. LOON (d) checks the prediction at round two, so the corrected block starts earlier and commits \emph{lap} at step 6. The upper insets compare the output-head rows at step two. The lower insets show projection and KV access on Hexagon.}

\label{fig:decoding-concepts}
\end{figure*}

For the shared stack in Figure~\ref{fig:looped-concept}(b), the token state is
\begin{equation}
    h_i^{(0)}=E(x_i),\qquad
    h_i^{(r)}=F_{\theta}\bigl(h_i^{(r-1)};\mathcal{C}_{<i}^{(r)}\bigr).
\end{equation}
Here $F_{\theta}$ denotes one traversal of the shared layers, including their normalization and residual operations, and $\mathcal{C}_{<i}^{(r)}$ contains their round-$r$ KV states for preceding positions. The traversal also produces the current position's KV states. Applying the output head to $h_i^{(r)}$ gives logits $z_i^{(r)}$ for the \emph{next} token. Under fixed-depth greedy decoding, $x_{i+1}=\arg\max_v z_i^{(R)}[v]$. Thus the state at position $i$ predicts the token at position $i+1$.

Weight sharing preserves one parameter set across rounds, while each round receives a different hidden state. Consequently, a shared layer generally produces different keys and values at different rounds. A cache entry is logically identified by $(\ell,r,i)$. For uniform layer dimensions, with $S$ cached positions, $H_{\mathrm{KV}}$ KV heads, head dimension $d_h$, and $b$ bytes per element, the recurrent cache payload is
\begin{equation}
    M_{\mathrm{KV}}=2LRSH_{\mathrm{KV}}d_hb.
\end{equation}
The factor two accounts for keys and values.

During prefill, each round processes the known input positions in parallel under a causal mask. During serial decoding, each token traverses the shared stack $R$ times before the next token is known. Self-speculation uses intermediate predictions to start the next position earlier.

\subsection{Speculative Decoding for Looped Models}
\label{sec:speculation}

Speculative decoding proposes a candidate continuation and checks it with the target model~\cite{specdecode}. For greedy decoding, verification accepts the matching prefix, emits the target's correction at the first mismatch, and invalidates dependent speculative work. Sampling requires an acceptance or coupling rule that preserves the target distribution. Self-speculative decoding obtains proposals from a cheaper execution of the target itself. Draft \& Verify skips intermediate layers during drafting~\cite{draftverify}, while LayerSkip uses early exits and continues verification through the remaining layers, reusing intermediate activations~\cite{layerskip}. In looped models, a readout after $d<R$ rounds can supply this proposal, and retained hidden states can continue toward full depth. Ouro discusses this use of intermediate readouts~\cite{ouro}. In a draft-then-verify schedule, shallow candidate generation and batched completion to depth $R$ occur in successive phases.

WaveFront and LoopSpec interleave shallow drafting with deeper verification~\cite{wavefront,loopspec}. We use WaveFront to illustrate the shared pipelining principle. It maintains positions at different depths and advances their ready states through one shared-stack invocation. With $R=4$ and draft depth $d=1$, position $i$ first runs round one and proposes $x_{i+1}$. The next invocation advances $i$ through round two and $i+1$ through round one. Repeating this process produces the diagonal schedule in Figure~\ref{fig:decoding-concepts}(b). When position $i$ reaches round four, its readout validates $x_{i+1}$. A match preserves the speculative continuation. A mismatch replaces $x_{i+1}$ and invalidates its computed state and dependent suffix. Full-depth readouts commit output tokens in order. Every surviving position still traverses the configured rounds. Speed comes from overlapping work across positions and reusing shared weights within each invocation. The example in Figure~\ref{fig:decoding-concepts}(b) shows a rejection at step four and a restart from the corrected token at step five.

Figure~\ref{fig:decoding-concepts} follows the same continuation, \emph{cat sat on my lap}, in all four schedules. Serial decoding takes four rounds per token, or 20 steps. In (b), the first shallow proposal, \emph{dog}, is corrected to \emph{cat} at step four. Subsequent shallow proposals match. WaveFront admits one new position at each step and commits \emph{lap} at step eleven.

CopyLoop can advance several new positions at once by copying a continuation from a matching suffix in the available context~\cite{copyloop,promptlookup}. In Figure~\ref{fig:decoding-concepts}(c), the copied tail fails screening. At step two, the first-round state of \emph{dog} predicts \emph{ran}. With no matching continuation to copy, the decoder advances \emph{ran} and then \emph{off}, leaving the outlined positions empty. Only at step four does the final-round prediction replace \emph{dog} with \emph{cat}. CopyLoop can then advance \emph{cat sat on my} together and commit \emph{lap} at step eight. Copying speeds up the restart, but the rounds spent extending \emph{dog} are lost.

\subsection{Execution on Mobile NPUs}
\label{sec:npu-background}

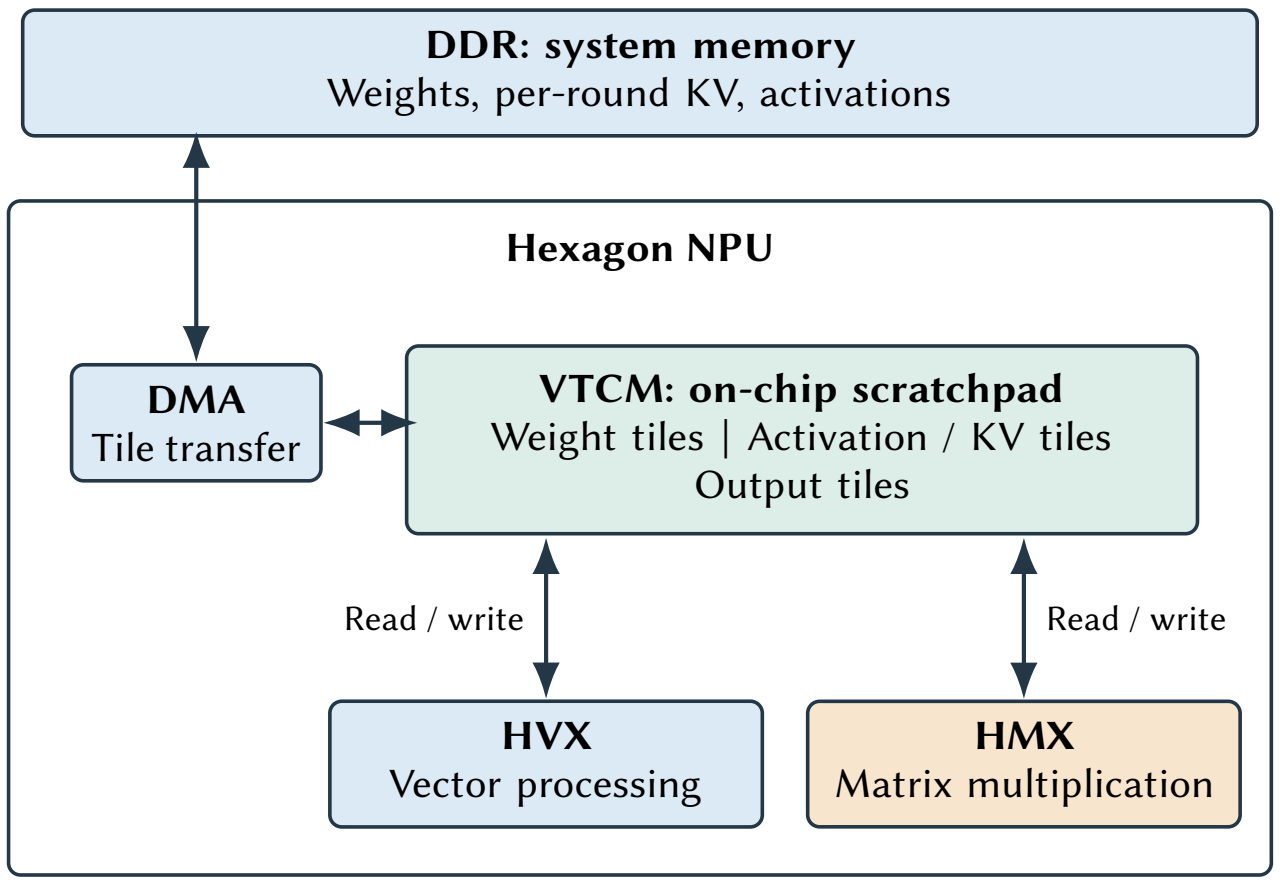
\begin{figure}[t]
    \centering
    \resizebox{\columnwidth}{!}{
\begin{tikzpicture}[x=1cm,y=1cm,font=\sffamily\scriptsize,>=Latex,
 box/.style={draw=conceptInk,rounded corners=2pt,line width=.6pt,align=center},
 flow/.style={<->,draw=conceptInk,line width=.7pt}]
\node[box,fill=conceptBlue,text width=7cm,minimum height=.65cm] (ddr) at (3.7,4.7)
 {\textbf{DDR: system memory}\\Weights, per-round KV, activations};
\draw[box] (0,0) rectangle (7.4,3.95);
\node[font=\sffamily\scriptsize\bfseries] at (3.7,3.65) {Hexagon NPU};
\node[box,fill=conceptBlue,minimum width=1.4cm,minimum height=.65cm] (dma) at (1.1,2.65) {\textbf{DMA}\\Tile transfer};
\node[box,fill=conceptGreen,text width=4.4cm,minimum height=1.1cm] (vtcm) at (4.65,2.55)
 {\textbf{VTCM: on-chip scratchpad}\\Weight tiles $\mid$ Activation / KV tiles\\Output tiles};
\node[box,fill=conceptBlue,text width=2.3cm,minimum height=.65cm] (hvx) at (3.15,.65) {\textbf{HVX}\\Vector processing};
\node[box,fill=conceptOrange,text width=2.3cm,minimum height=.65cm] (hmx) at (5.95,.65) {\textbf{HMX}\\Matrix multiplication};
\draw[flow] (1.1,4.36) -- (dma.north);
\draw[flow] (dma.east) -- (2.4,2.65);
\draw[flow] (3.15,1.98) -- node[left,font=\sffamily\tiny] {Read / write} (hvx.north);
\draw[flow] (5.95,1.98) -- node[right,font=\sffamily\tiny] {Read / write} (hmx.north);
\end{tikzpicture}}
    \caption{Hexagon resources and the tiled data path used by LOON. DMA moves tiles between DDR and VTCM; HVX and HMX perform vector and matrix operations.}
    \label{fig:npu-memory-hierarchy}
\end{figure}

At a given shared layer, collect $B$ ready activation rows into $H\in\mathbb{R}^{B\times d}$. A projection applies $Y=HW$ with the same $W$ to every row, including rows from different rounds. Attention instead associates each query with the KV states of its own layer and round and the valid causal prefix of its candidate sequence. A later position can advance only when its required earlier states are available. Candidate admission, advancement, and rollback change both $B$ and the distribution of rows across rounds.

Qualcomm Hexagon combines vector and matrix execution resources with local on-chip memory~\cite{hexagonfaq}. Figure~\ref{fig:npu-memory-hierarchy} shows the tiled data path: weights and per-round KV histories reside in DDR, DMA transfers working tiles to vector tightly coupled memory (VTCM), and HVX and HMX process the resident data. HVX performs vector work such as weight unpacking, while HMX executes supported matrix operations. VTCM capacity bounds the working set held near these units. Prior Hexagon work exploits matrix parallelism through tile-aware quantization and optimized vector operations~\cite{nputts}. Cross-layer measurements further show that mobile LLM efficiency depends on both backend execution and memory-system behavior~\cite{npuready}. Efficient execution depends on matrix shape, tile size, and overlap between preparation and computation. Larger batches can amortize weight preparation, while attention must also move the histories selected by each row.

We measure decode throughput as $\sum_s c_s/\sum_s t_s$, where $c_s$ is the number of output tokens committed at execution step $s$ and $t_s$ includes device execution and host scheduling for that step. A speculative schedule influences committed progress and the work presented to the backend. Its performance also depends on the backend cost of that work. StepPack and RoundKV target the time per step by grouping projections by step and attention by round. TileCheck can change how many steps a suffix needs to reach full-depth commit.

\section{LOON Design}
\label{sec:design}
\begin{figure*}[t]
    \centering
    \input{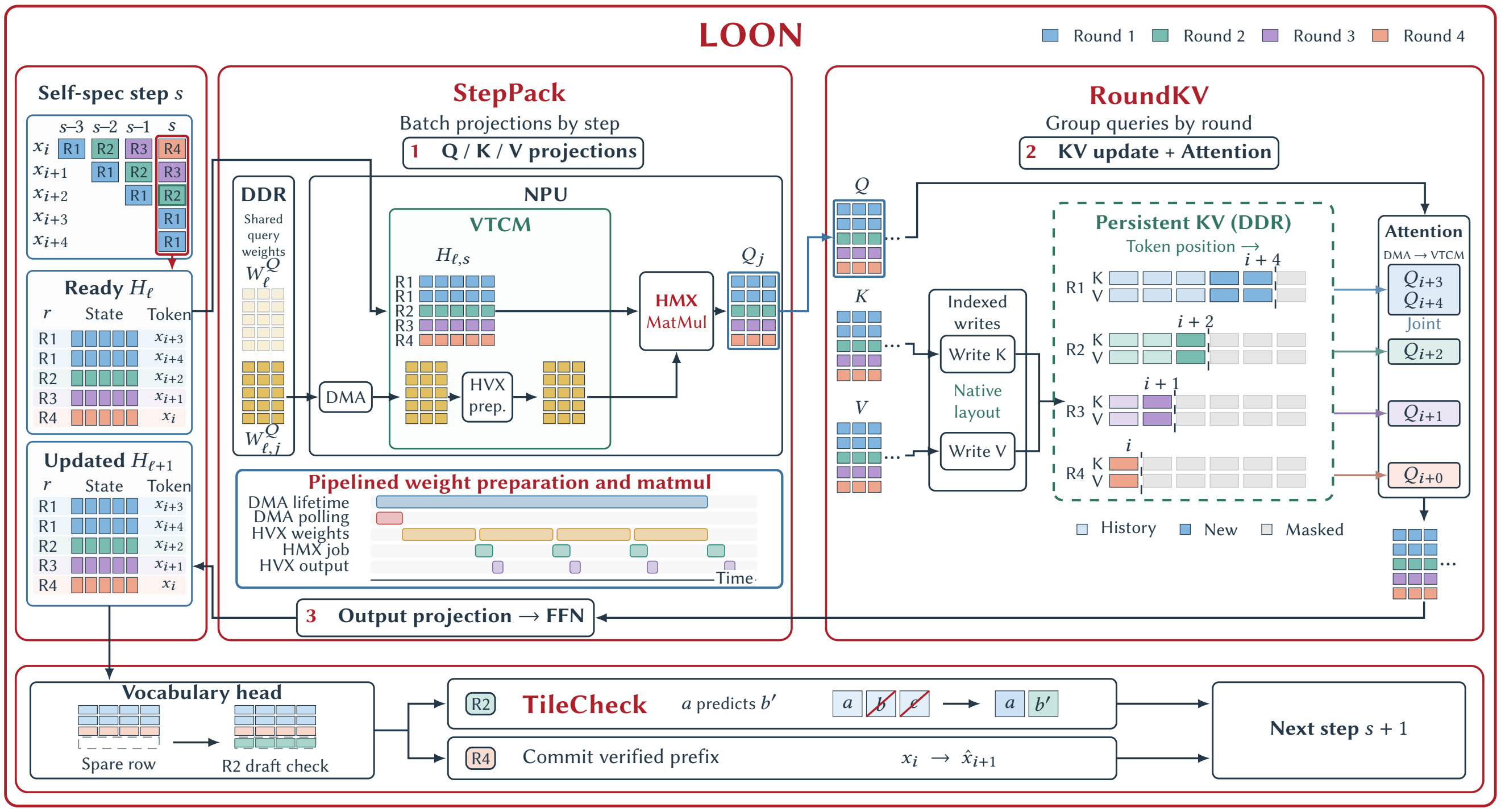}
    \caption{Overview of LOON. StepPack projects five ready rows at step $s$. The outlined $Q_j$ follows one block of the query projection. RoundKV lets the two round-one queries read the same native-layout history up to their respective positions. At the vocabulary head, TileCheck uses a spare row in the same tile to predict from a selected R2 state and repair the draft on a mismatch. R4 predictions commit the verified prefix.}
    \label{fig:looppun-overview}
\end{figure*}

Figure~\ref{fig:looppun-overview} follows a batch of speculative tokens through one shared layer. The same rows form one projection batch, several round-specific attention groups, and a smaller set of predictions at the output head. We derive each grouping from the work its rows can share.

\subsection{Execution Model}
\label{sec:execution-model}
Let $s$ index a decoding step, $\ell$ a physical layer in the shared stack of $L$ layers, and $r\in\{1,\ldots,R\}$ a recurrent round. One step advances each ready token by one round. \mbox{Its ordered batch and round groups are}
\begin{align}
 \mathcal B_s &= \big((i_b,r_b,h_b)\big)_{b=1}^{B_s},\notag\\
 G_{s,r} &= \{b\in\{1,\ldots,B_s\}:r_b=r\},\quad n_{s,r}=|G_{s,r}|.
 \label{eq:loon-groups}
\end{align}
The batch has $B_s$ rows indexed by $b$. Round $r$ is \emph{active} at step $s$ if at least one ready row belongs to it ($n_{s,r}>0$). Here $i_b$ is a zero-based token position, $r_b$ is the round about to execute, and $h_b$ is its input state. A row is ready when its input and its causal predecessors' same-round KV states are available, including keys and values produced in the current batch. The runtime orders rows by round and preserves position order within each group. It retains the mapping back to the decoder's sequence order for screening and commit. For example, the five rows in Figure~\ref{fig:looppun-overview} span four active rounds with row counts $(2,1,1,1)$.

For a step taking $t_s$ seconds and committing $c_s$ tokens, decode time per committed token over a request is $\sum_s t_s/\sum_s c_s$. A step can have $c_s=0$. StepPack and RoundKV reduce the work for a given $\mathcal B_s$. TileCheck acts on a different term in this accounting: an intermediate correction changes the batches executed before the next commit. The decoder reuses graphs across steps with compatible shapes, supplying current positions, cache indices, and readout selections for each invocation.

\subsection{StepPack: Step-Oriented Projection Execution}
\label{sec:roundpack}
Each projection at layer $\ell$ uses the same weights $W_\ell$ across rounds. Let $H_r$ denote its input rows for $G_{s,r}$ in this step. Row concatenation commutes with the projection:
\begin{equation}
 \operatorname{concat}_r(H_rW_\ell)
 = \big(\operatorname{concat}_r H_r\big) W_\ell .
 \label{eq:step-concat}
\end{equation}
The left side permits a separate submission for each round. StepPack uses the right side for each Q, K, V, output, and FFN projection. With $H=\operatorname{concat}_r H_r$ and $X=\operatorname{Norm}_{\ell}(H)$ the pre-attention RMS-normalized input, $W_\ell^Q,W_\ell^K,W_\ell^V$ project $X$ into queries, keys, and values. Rotary position embeddings (RoPE) rotate the query and key at each token position. After attention, $\operatorname{OutputFFN}_{\ell}$ applies the output projection and feed-forward network to the rejoined rows, including the layer's normalizations and residual connections.

Packing the rows changes how often the kernel prepares the same weights. Consider one output-column block $W_{\ell,j}$ and a kernel that prepares it once per activation tile of $u$ rows. The number of preparations for separate round groups versus the packed batch is
\begin{equation}
 N_{\rm split}=\sum_r\left\lceil n_{s,r}/u\right\rceil
 \;\geq\; N_{\rm pack}=\left\lceil B_s/u\right\rceil .
 \label{eq:step-tiles}
\end{equation}
When $B_s\leq u$, a single preparation serves all active rounds. For the five-row example, four preparations become one under this tile model. The identity explains the value of preserving cross-round batching already exposed by the speculative schedule. In a controlled 17-step replay, separate round groups required the equivalent of 47 full FFN weight transfers into on-chip memory. Packing the rows reduced this to 17.

Even with the rows packed, HMX can finish multiplying one weight block before the next is ready. StepPack overlaps the two stages by keeping the activation tile in VTCM while preparing the next weight block. DMA transfers quantized weights, HVX prepares the FP16 tiles, and HMX multiplies them. The Hexagon backend supplies an asynchronous HMX path. StepPack enables it for eligible small Q4\_0 projections when the raw, prepared, activation, output, and scratch buffers fit in the session's VTCM and the projection spans multiple output blocks.

\begin{figure}[!htbp]
    \centering
    \includegraphics[width=\columnwidth]{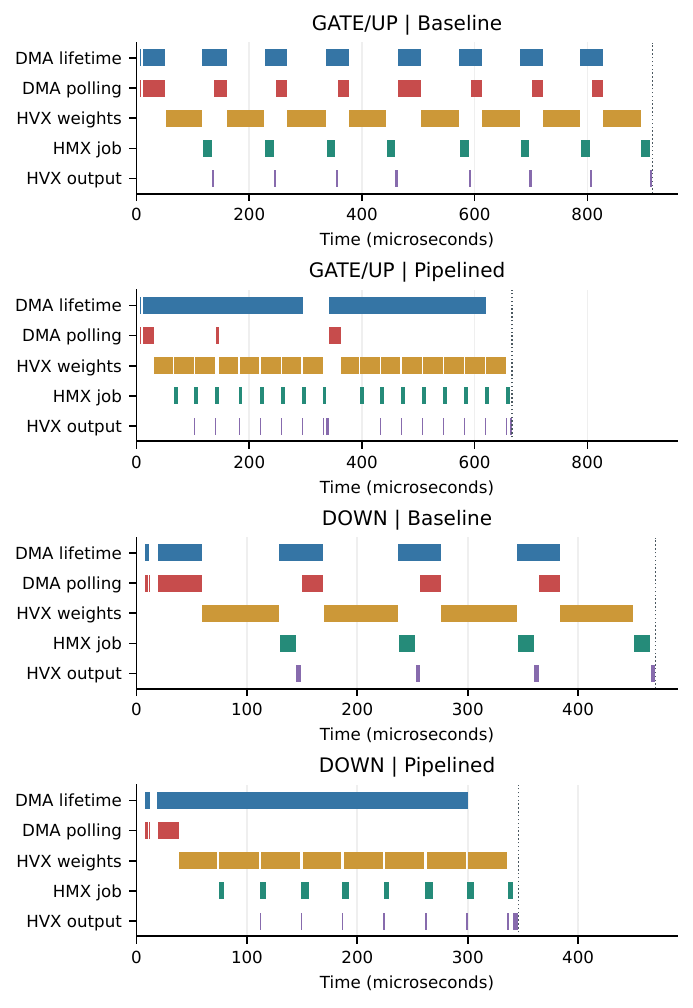}
    \caption{Measured FFN timelines for an eight-row batch. Each projection is shown with the small-matrix pipeline disabled and enabled.}
    \label{fig:profile-projection-timeline}
\end{figure}

For $J$ blocks with uniform preparation time $P$ and matrix time $C$, the ideal two-stage schedule gives
\begin{align}
 T_{\rm serial}&=J(P+C),\notag\\
 T_{\rm pipe}&=P+C+(J-1)\max(P,C).
 \label{eq:step-pipeline}
\end{align}
The first block fills the pipeline and the last drains it. The maximum overlap is $(J-1)\min(P,C)$, so a single output block offers no inter-block overlap. In the kernel, completion events govern buffer reuse and output stores also occupy HVX. Figure~\ref{fig:profile-projection-timeline} shows the overlap attained by the FFN projections on the device.

\subsection{RoundKV: Round-Oriented Attention and Persistent State}
\label{sec:roundkv}
The grouping in Equation~\eqref{eq:step-concat} changes at attention. At physical layer $\ell$, round $r$ has its own bank $(K_{\ell,r},V_{\ell,r})$ because its keys and values depend on that round's hidden states. For bank capacity $S$ and $0\leq i_b<S$, the logical write address is
\begin{equation}
 \begin{aligned}
  \rho_b &= (r_b-1)S+i_b,\\
  (r_b,i_b) &= (1+\lfloor\rho_b/S\rfloor,\,\rho_b\bmod S).
 \end{aligned}
 \label{eq:round-address}
\end{equation}
The layer-wide banks $\mathcal K_\ell,\mathcal V_\ell$ expose the round slices $K_{\ell,r},V_{\ell,r}$. Indexing a bank by the vector $\rho=(\rho_b)_b$ writes one entry per ready row. The addresses persist across steps, so later queries can revisit the same history. The runtime issues one indexed update for K and one for V per physical layer over the ready rows. The respective write kernels map each logical address to the FP16 layout required by HMX. Both layouts tile 32 token positions by 32 head dimensions, with different element orderings for K and V. A subsequent DMA read brings the tile into VTCM already ordered for its matrix operation.

Queries in the same round can now read a common bank, but a later query may see positions that an earlier one cannot. For one attention head of dimension $d_h$, stack queries for $G_{s,r}$ into $Q_r$. Let $M_r[b,j]$ be zero if position $j\le i_b$ is valid on row $b$'s current causal prefix and $-\infty$ otherwise. Suppressing the layer index, joint attention for that group computes
\begin{equation}
 A_r=\operatorname{softmax}_{\rm row}\!\left(
 Q_rK_r^{\mathsf T}/\sqrt{d_h}+M_r\right)V_r .
 \label{eq:round-attn}
\end{equation}
Row-wise normalization gives each query the result of its own masked attention while allowing several rows to consume one loaded history tile. For example, the two round-one queries at $i+3$ and $i+4$ in Figure~\ref{fig:looppun-overview} use the same bank. Only the latter can see the KV entry at $i+4$. RoundKV uses views into the round-grouped rows and concatenates the $A_r$ in that same order for the output projection.

A suffix correction invalidates the discarded positions. Their bytes can remain in the cache: the row masks exclude them and recomputation overwrites each address before it becomes visible again. Thus rollback changes the valid prefix while the bank allocation and tile layout persist.

\subsection{TileCheck: Early Correction Within a Readout Tile}
\label{sec:roundscout}
CopyLoop can keep advancing a copied suffix after it passes shallow screening. If the prediction changes at a later round, that work is discarded. Checking an intermediate state requires a vocabulary projection. TileCheck schedules these checks where a readout tile has spare rows and where a correction can retire several dependent tokens.

For four-round CopyLoop, the mandatory readout set is $D_s=G_{s,1}\cup G_{s,4}$, with $m_s=|D_s|$. TileCheck budgets rows using the Hexagon HMX matrix kernel's tile height, $w=32$. R2 gives the first updated prediction after R1. We check a candidate when at least one more live token already depends on it. Counting the candidate itself gives a threshold of two live positions after the predicting row. Let $d_b$ count these positions after row $b$ before screening. The available slots $u_s$ and eligible rows $E_s$ are
\begin{align}
 u_s &= w\lceil m_s/w\rceil-m_s,\notag\\
 E_s &= \{b\in G_{s,2}:d_b\geq 2\}.
 \label{eq:check-budget}
\end{align}
Select the first $k_s=\min(u_s,|E_s|)$ rows of $E_s$ in increasing token position. Denote this selection by $U_s$ and the full readout set by $\mathcal R_s=D_s\cup U_s$. After output RMS normalization ($\operatorname{Norm}_{\rm out}$), $H[\mathcal R_s]$ selects these rows in batch order. The vocabulary-head matrix $W_{\rm vocab}$ maps each selected row to next-token logits. This budget preserves the number of row tiles at HMX granularity,
\begin{equation}
 \left\lceil (m_s+k_s)/w\right\rceil
    =\left\lceil m_s/w\right\rceil .
 \label{eq:check-tiles}
\end{equation}
When the last tile is full, $k_s=0$. The backend selects the readout kernel for the resulting row count and can use HVX for small batches. The oldest-first order gives the earliest possible disagreement in the selected suffix priority.

Figure~\ref{fig:decoding-concepts}(d) shows the check at step two. Alongside the ordinary prediction of \emph{ran} from \emph{dog}, TileCheck puts the already computed second-round state of \emph{the} in a spare output-head row. That row predicts \emph{cat} as the next token. LOON therefore starts \emph{cat sat on my} at step three, two steps before CopyLoop. Both schedules commit \emph{cat} at step four, but the head start lets LOON commit \emph{lap} at step six instead of eight.

\begin{algorithm}[!htbp]
\caption{One LOON step under four-round CopyLoop}
\label{alg:loon-step}
\small
\begin{algorithmic}[1]
\Require Ready rows after CopyLoop extension, per-round KV banks
\State $H\gets\operatorname{concat}_r H_r$
\State $U_s\gets$ oldest $k_s$ rows of $E_s$;\quad $\mathcal R_s\gets D_s\cup U_s$
\For{each shared layer $\ell$}
  \State \textbf{StepPack}\quad $X\gets\operatorname{Norm}_\ell(H)$
  \State $(Q,K,V)\gets(XW_\ell^Q,XW_\ell^K,XW_\ell^V)$
  \State $(Q,K)\gets\operatorname{RoPE}(Q,K;\,(i_b)_b)$
  \State \textbf{RoundKV}\quad $\rho_b\gets(r_b-1)S+i_b$
  \State $\mathcal K_\ell[\rho]\gets K,\quad \mathcal V_\ell[\rho]\gets V$
  \For{each active round $r$}
    \State $A_r\gets\operatorname{softmax}_{\rm row}\!\left(\frac{Q_r K_{\ell,r}^{\mathsf T}}{\sqrt{d_h}}+M_r\right)V_{\ell,r}$
  \EndFor
  \State $H\gets\operatorname{OutputFFN}_\ell(H,\operatorname{concat}_r A_r)$
\EndFor
\State $H'\gets\operatorname{Norm}_{\rm out}(H)$;\quad carry $H'_b$ forward for each continuing row $b$.
\State $(\hat x_{i_b+1})_{b\in\mathcal R_s}\gets\arg\max_{\rm vocab}\!\left(H'[\mathcal R_s]W_{\rm vocab}\right)$
\State \textbf{R1}\quad Keep the matching prefix and queue its next prediction.
\State \textbf{TileCheck}\quad At the first surviving R2 mismatch $(i+1)$, replace the suffix with $\hat x_{i+1}$.
\For{each leading R4 row $i$ in order}
  \State Commit $\hat x_{i+1}$ and retire $i$. Stop at EOS or length limit.
  \State If the successor is absent or differs, restart the suffix at $\hat x_{i+1}$ and \textbf{break}.
\EndFor
\State Admit the next head, if pending.
\end{algorithmic}
\end{algorithm}

\begin{figure*}[!t]
    \centering
    \includegraphics[width=\textwidth]{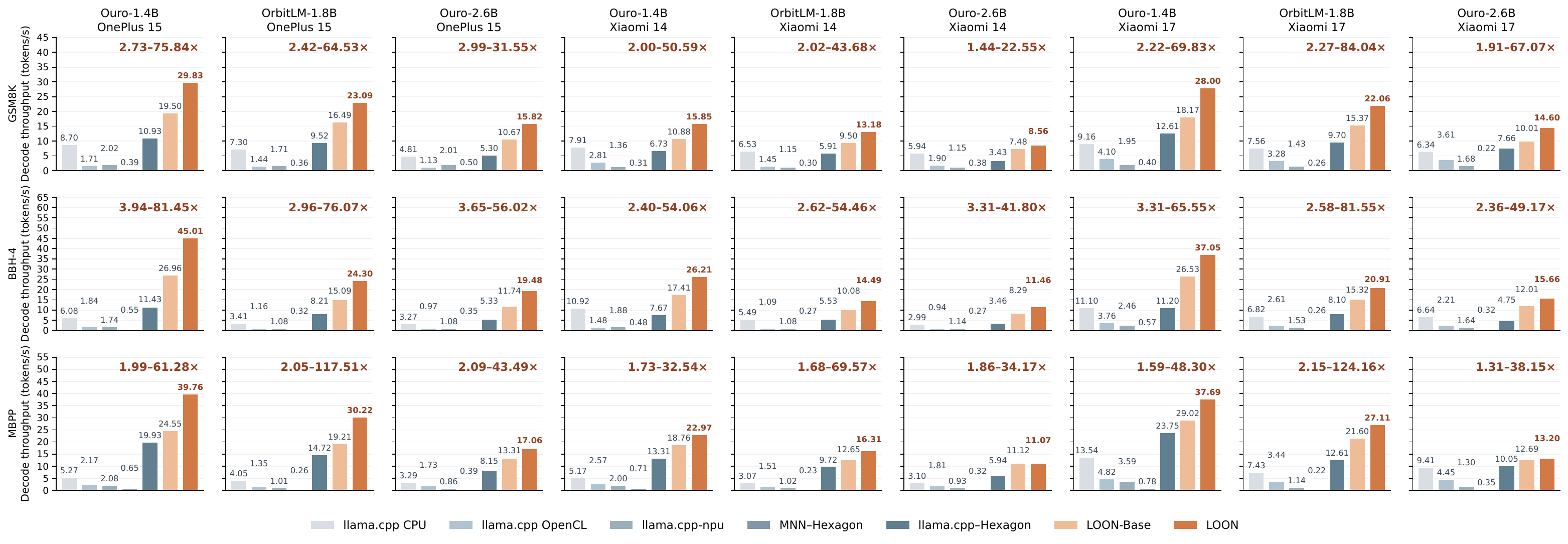}
    \caption{Decode throughput across 27 device--model--workload combinations. Each range gives LOON's speedup over the fastest and slowest external baselines shown in that panel. Across panels, the speedup over the fastest baseline ranges from $1.31\times$ to $3.94\times$.}
    \label{fig:main-performance}
\end{figure*}

\section{Implementation on Hexagon}
LOON extends a llama.cpp-based runtime and its Hexagon backend~\cite{llamacpp}. The host maintains live candidates in position order. At each step it selects the readout rows, groups the ready states by round, and passes positions, KV indices, and causal bounds to a reusable execution graph. The device uses a combined row matrix for the projections and round-specific views for attention. The projection kernels use the backend's asynchronous matrix path to overlap preparation of quantized weight blocks with HMX execution for eligible small matrices. The indexed KV writes produce the layouts consumed by subsequent attention kernels. Back on the host, shallow readouts screen the proposed block, selected intermediate readouts can repair a suffix, and final-round readouts commit tokens in order.

\section{Evaluation}
\subsection{Experimental Setup}
Table~\ref{tab:platforms} lists the three evaluation phones. Xiaomi~14 runs Hexagon v75, while OnePlus~15 and Xiaomi~17 run Hexagon v81.

\begin{table}[!htb]
\centering
\caption{Evaluation platforms. INT8 TOPS are reported per SoC~\cite{wang2026lladacpp}.}
\label{tab:platforms}
\small
\setlength{\tabcolsep}{2pt}
\begin{tabular*}{\columnwidth}{@{}l@{\extracolsep{\fill}}cccr@{}}
\toprule
\textbf{Device} & \textbf{Year} & \textbf{SoC} & \textbf{Memory} & \shortstack{\textbf{NPU INT8}\\\textbf{TOPS}}\\
\midrule
OnePlus 15 & 2025 & SM8850 & 16\,GB LPDDR5X & 89.4\\
Xiaomi 14  & 2023 & SM8650 & 16\,GB LPDDR5X & 45\\
Xiaomi 17  & 2025 & SM8850 & 16\,GB LPDDR5X & 89.4\\
\bottomrule
\end{tabular*}
\end{table}

Our workload suite comprises mathematical reasoning on GSM8K~\cite{gsm}, reasoning on BIG-Bench Hard (BBH)~\cite{bbh}, and Python program synthesis on MBPP~\cite{mbpp}. For task accuracy, all models and configurations share a set of 256 questions per benchmark, with 64 questions from each of four BBH subtasks. Figure~\ref{fig:main-performance} fixes CopyLoop~\cite{copyloop} across execution frameworks and backends. Separate experiments examine serial autoregressive decoding and WaveFront~\cite{wavefront}.

With CopyLoop held fixed, we compare llama.cpp on CPU, llama.cpp with its OpenCL GPU backend, and three NPU implementations. Two of the NPU implementations use llama.cpp-npu~\cite{nputts} and MNN--Hexagon. For the third, we port the looped models and CopyLoop to the upstream llama.cpp Hexagon backend~\cite{llamacpp}. We call this initial port \textbf{llama.cpp--Hexagon}.

We build two configurations on this port. \textbf{LOON-Base} groups queries from the same round into one attention operation, retaining the ordinary KV layout and upstream projection kernels. The full \textbf{LOON} system adds StepPack's weight pipeline for small projections, RoundKV's native-layout KV writes and reads, and TileCheck's selective intermediate checks. For each configuration, we divide the full LOON throughput by the highest throughput among the five comparison backends. LOON-Base also provides an internal reference for measuring the incremental module gains.

\subsection{End-to-End Decoding Performance}

Across the 27 configurations in Figure~\ref{fig:main-performance}, the gain over the fastest competing backend ranges from $1.31\times$ on Xiaomi~17 with Ouro-2.6B and MBPP to $3.94\times$ on OnePlus~15 with Ouro-1.4B and BBH-4. On Ouro-1.4B GSM8K, LOON-Base reaches 10.88 tokens/s on Xiaomi~14 and 19.50 tokens/s on OnePlus~15. Enabling the training-free R2 check raises throughput from 14.13 to 15.85 tokens/s on Xiaomi~14 and from 25.55 to 29.83 tokens/s on OnePlus~15. The fastest comparison backend on Xiaomi~14 is llama.cpp CPU at 7.91 tokens/s, giving a $2.00\times$ speedup. On OnePlus~15, the full system reaches 29.83 tokens/s and 4.82 seconds per request, compared with 19.50 tokens/s and 7.02 seconds for LOON-Base.

\subsection{Module Ablations}
\label{sec:module-ablation}
We measure cumulative optimizations on OnePlus~15 with Ouro-1.4B, Q4\_0 weights, and four-round greedy CopyLoop with a copy limit of six. The starting point is the official llama.cpp implementation. Enabling joint attention gives LOON-Base. We then add RoundKV's native-layout KV path, StepPack's projection pipeline, and finally TileCheck's selective R2 check.

\begin{table}[t]
\centering
\caption{Cumulative execution optimizations on OnePlus~15 with Ouro-1.4B. Gain is decode throughput relative to llama.cpp--Hexagon.}
\label{tab:module-ablation}
\small
\setlength{\tabcolsep}{3pt}
\begin{tabular}{@{}lrrrl@{}}
\toprule
Cumulative configuration & Decode & Gain & Request & Design\\
 & (tok/s) & & (s) & \\
\midrule
llama.cpp--Hexagon & 10.93 & $1.00\times$ & 11.59 & --\\
+ Joint attention & 19.50 & $1.78\times$ & 7.02 & LOON-Base\\
+ RoundKV & 22.41 & $2.05\times$ & 6.20 & --\\
+ StepPack & 25.55 & $2.34\times$ & 5.49 & --\\
+ TileCheck & 29.83 & $2.73\times$ & 4.82 & LOON\\
\bottomrule
\end{tabular}
\end{table}

Grouping same-round queries raises throughput from 10.93 to 19.50 tokens/s (Table~\ref{tab:module-ablation}). RoundKV and StepPack together add 31.0\% over LOON-Base, and TileCheck adds a further 16.8\%. Full LOON gains 53.0\% over LOON-Base. Against llama.cpp--Hexagon it delivers $2.73\times$ the throughput and cuts request latency from 11.59 to 4.82 seconds.

\begin{figure}[!b]
\centering
\includegraphics[width=\linewidth]{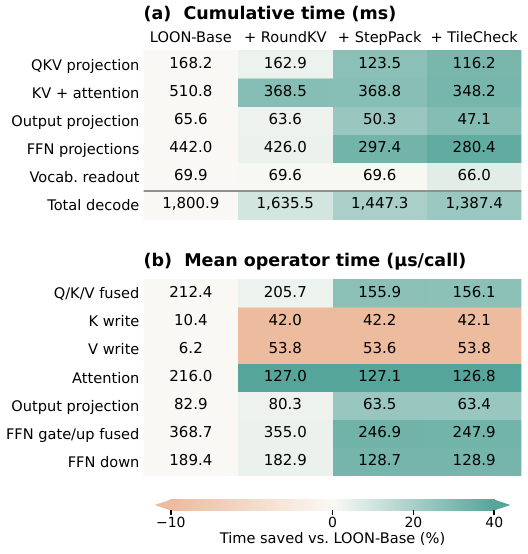}
\caption{Decode performance of Ouro-1.4B on OnePlus~15. Columns add one module at a time. (a) Cumulative time by operator group and for the full decode. (b) Mean device time per operator call. Both panels color each row by time saved relative to LOON-Base.}
\label{fig:operator-performance}
\end{figure}

\subsection{Operator-Level Performance}
\label{sec:operator-performance}
Figure~\ref{fig:operator-performance} shows how each module affects cumulative decode time and mean time per operator call on OnePlus~15. RoundKV reduces the combined KV-update and attention time from 510.8 to 368.5\,ms. On the same sequence of execution steps, StepPack reduces the combined QKV, output, and FFN projection time from 652.5 to 471.2\,ms. Panel (b) shows where these savings arise. RoundKV writes K and V directly in the HMX tile layout, so subsequent attention calls can read each history tile without repacking it. Over the same decode steps, KV writes cost an additional 62.9\,ms, while the 2,304 attention calls save 205.2\,ms in total (216.0 to 127.0\,$\mu$s per call), for a net saving of 142.3\,ms. StepPack reduces the fused FFN gate/up projection from 355.0 to 246.9\,$\mu$s per call. TileCheck saves a further 1.93\,ms per committed token, bringing instrumented decode time from 58.09\,ms with LOON-Base to 44.76\,ms with full LOON.

\begin{table}[!t]
\centering\small
\caption{Task accuracy on Xiaomi~17 with greedy CopyLoop. Parentheses give the difference from llama.cpp--Hexagon in percentage points. Brackets give its 95\% confidence interval.}
\label{tab:task-accuracy}
\setlength{\tabcolsep}{3pt}
\begin{tabular}{@{}lccc@{}}
\toprule
Task & llama.cpp--Hexagon & LOON-Base & LOON\\
\midrule
\multicolumn{4}{l}{\textbf{Ouro-1.4B}}\\
GSM8K & 75.00\% & 75.00\% ($ 0.00 $) & 75.39\% ($ +0.39 $)\\[-2pt]
 &  & \scriptsize $[-1.2, 1.2]$ & \scriptsize $[-2.0, 2.7]$\\[1pt]
BBH-4 & 79.30\% & 79.69\% ($ +0.39 $) & 78.91\% ($ -0.39 $)\\[-2pt]
 &  & \scriptsize $[0.0, 1.2]$ & \scriptsize $[-1.2, 0.0]$\\[1pt]
MBPP & 63.28\% & 60.94\% ($ -2.34 $) & 62.50\% ($ -0.78 $)\\[-2pt]
 &  & \scriptsize $[-5.5, 0.0]$ & \scriptsize $[-3.9, 1.6]$\\[1pt]
\addlinespace
\multicolumn{4}{l}{\textbf{OrbitLM-1.8B}}\\
GSM8K & 72.66\% & 72.27\% ($ -0.39 $) & 73.44\% ($ +0.78 $)\\[-2pt]
 &  & \scriptsize $[-2.3, 1.6]$ & \scriptsize $[-0.8, 2.3]$\\[1pt]
BBH-4 & 63.28\% & 63.67\% ($ +0.39 $) & 62.89\% ($ -0.39 $)\\[-2pt]
 &  & \scriptsize $[-1.2, 2.0]$ & \scriptsize $[-2.0, 1.2]$\\[1pt]
MBPP & 47.66\% & 46.88\% ($ -0.78 $) & 49.22\% ($ +1.56 $)\\[-2pt]
 &  & \scriptsize $[-2.3, 0.0]$ & \scriptsize $[0.0, 3.9]$\\[1pt]
\addlinespace
\multicolumn{4}{l}{\textbf{Ouro-2.6B}}\\
GSM8K & 80.86\% & 81.64\% ($ +0.78 $) & 81.25\% ($ +0.39 $)\\[-2pt]
 &  & \scriptsize $[0.0, 2.0]$ & \scriptsize $[-1.2, 2.3]$\\[1pt]
BBH-4 & 82.81\% & 83.59\% ($ +0.78 $) & 82.42\% ($ -0.39 $)\\[-2pt]
 &  & \scriptsize $[0.0, 2.0]$ & \scriptsize $[-2.0, 0.8]$\\[1pt]
MBPP & 73.44\% & 72.66\% ($ -0.78 $) & 73.44\% ($ 0.00 $)\\[-2pt]
 &  & \scriptsize $[-3.9, 1.6]$ & \scriptsize $[-2.3, 2.3]$\\[1pt]
\bottomrule
\end{tabular}
\end{table}

\subsection{Task Accuracy}
\label{sec:task-quality}
Table~\ref{tab:task-accuracy} measures the effect of LOON on task outcomes with CopyLoop held fixed. We score the final answer on GSM8K and BBH-4 and run the generated program against the MBPP tests. On Xiaomi~17, accuracy differences between full LOON and llama.cpp--Hexagon range from $-0.78$ percentage points for Ouro-1.4B on MBPP to $+1.56$ points for OrbitLM-1.8B on MBPP. All nine 95\% confidence intervals include zero, so we find no statistically significant decrease in task accuracy with LOON in any of these comparisons. NPU batch shape can affect greedy decoding when two token scores are nearly tied. In one such OrbitLM case, replaying both runs one row at a time produced bitwise-identical final-round logits at the first position where their outputs differed.

\begin{figure}[!t]
\centering
\includegraphics[width=\columnwidth]{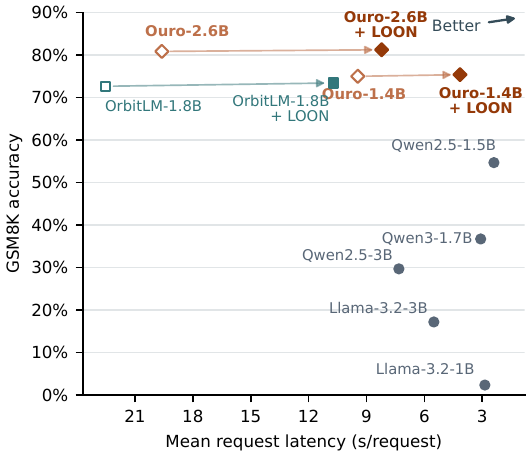}
\caption{Accuracy and mean request latency on the same GSM8K questions. Arrows connect four-round serial decoding to full LOON for each Ouro model.}
\label{fig:gsm-model-choice}
\end{figure}

To see how model choice affects both accuracy and response time, we compare three looped models and five dense models on the same GSM8K questions (Figure~\ref{fig:gsm-model-choice}). LOON reduces mean request latency from 9.45 to 4.15 seconds for Ouro-1.4B ($2.27\times$) and from 19.60 to 8.21 seconds for Ouro-2.6B ($2.39\times$). Both Ouro models achieve higher GSM8K accuracy than the five dense models but have longer request latencies with serial decoding. With LOON, both occupy the high-accuracy end of the accuracy--latency Pareto frontier among the configurations shown, all of which use models with at most 3B parameters.

\subsection{TileCheck Corrections}
We toggle TileCheck on Xiaomi~17 with StepPack and RoundKV enabled for 32 requests per benchmark. Of 716 revisions, 591 receive a final-round prediction from the same parent and 491 match it (83.1\%). Despite similar hit rates, TileCheck saves 15.0\% of decode steps per token on BBH and 3.6\% on MBPP (Table~\ref{tab:tilecheck-effects}).

\begin{table}[!htb]
\centering\small
\caption{TileCheck on Ouro-1.4B, Xiaomi~17. Steps and token-rounds saved are per decoded token, relative to TileCheck off.}
\label{tab:tilecheck-effects}
\setlength{\tabcolsep}{3pt}
\begin{tabular}{@{}lrrr@{}}
\toprule
 & & \multicolumn{2}{c}{Work saved} \\
\cmidrule(lr){3-4}
Task & Hit rate & Steps & Token-rounds \\
\midrule
GSM8K & 83.1\% & 10.0\% & 11.0\% \\
BBH & 84.2\% & 15.0\% & 13.4\% \\
MBPP & 80.9\% & 3.6\% & 4.3\% \\
\midrule
Pooled & 83.1\% & 8.5\% & 9.2\% \\
\bottomrule
\end{tabular}
\end{table}

\subsection{Generality Across Speculative Decoding Algorithms}
\label{sec:cross-algorithm}
\begin{figure}[!htb]
\centering
\includegraphics[width=\columnwidth]{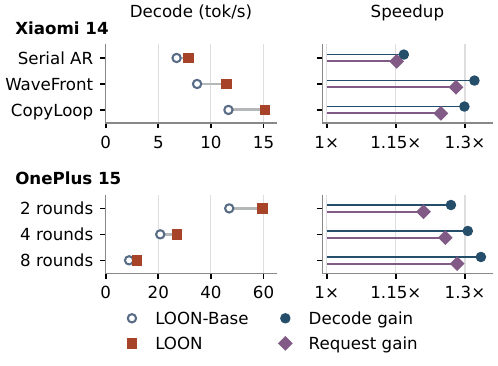}
\caption{Ouro-1.4B across decoding schedules on Xiaomi~14 at four rounds (top) and CopyLoop target depths on OnePlus~15 (bottom). Speedups compare LOON with LOON-Base on the same requests.}
\label{fig:decoder-generality}
\end{figure}

Figure~\ref{fig:decoder-generality} shows the effect of applying the same execution optimizations to serial decoding, WaveFront, and CopyLoop on Xiaomi~14. Decode throughput improves by $1.17$--$1.32\times$, and request speed by $1.15$--$1.28\times$. WaveFront and CopyLoop expose different batches of ready token--round states, while both benefit from organizing shared-weight computation and recurrent state access separately. In principle, LOON can support other pipelined self-speculative decoding schedules for looped models: StepPack and RoundKV require the scheduler to expose each ready token's position, round, and visible history. TileCheck additionally requires a schedule that can revise a speculative suffix after an intermediate readout.

\begin{figure}[!tb]
\centering
\includegraphics[width=\columnwidth]{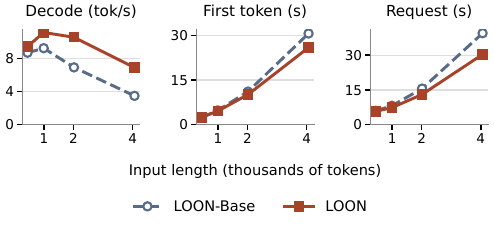}
\caption{Greedy decoding with Ouro-1.4B on Xiaomi~14 at four input lengths.}
\label{fig:context-sensitivity}
\end{figure}

\begin{figure*}[!t]
    \centering
    \includegraphics[width=\textwidth]{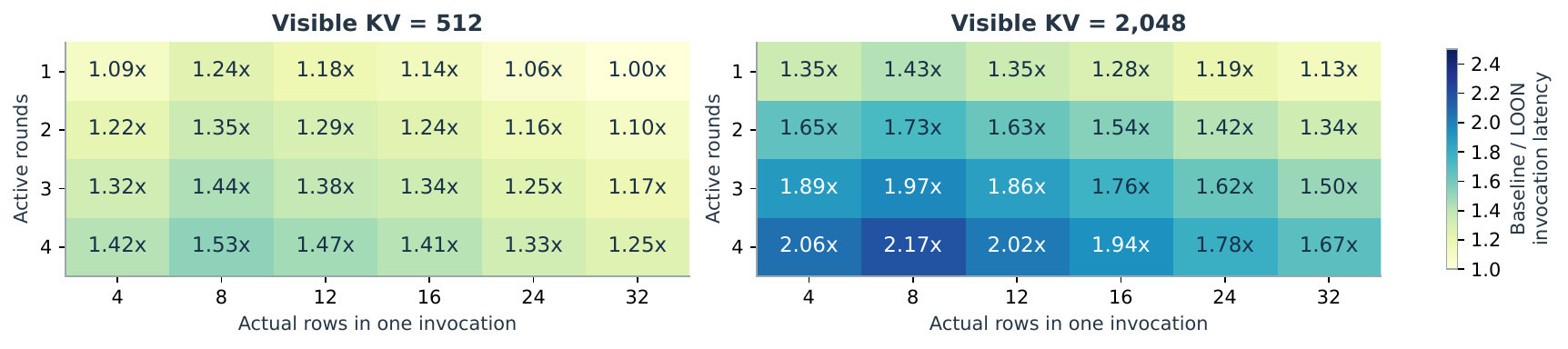}
    \caption{Effect of batch size and round composition on LOON's invocation speedup on Xiaomi~14 with Ouro-1.4B. Each cell aggregates the measured round compositions at the given row count and number of active rounds.}
    \label{fig:profile-batch-composition}
\end{figure*}

\subsection{Greedy Decoding and Sampling}
\label{sec:sampling}
Does changing how the target selects a token change the benefit of StepPack and RoundKV? We run four-round CopyLoop on OnePlus~15 with Ouro-1.4B on GSM8K, using either greedy selection or full-vocabulary sampling at temperature 0.8. Within each policy, we compare the joint-attention baseline with StepPack and RoundKV enabled together. All four configurations use the same 32-row HMX projection width with TileCheck disabled. For sampling, we first check the verifier's next-token distributions against serial four-round decoding on identical prefixes.

\begin{table}[!htb]
\centering\small
\caption{Effect of StepPack and RoundKV under two token-selection policies. Gains compare the two configurations within each policy.}
\label{tab:sampling}
\setlength{\tabcolsep}{3pt}
\begin{tabular}{@{}lrrr@{}}
\toprule
 & \multicolumn{3}{c}{Decode throughput (tok/s)}\\
\cmidrule(l){2-4}
Policy & Base & Both & Gain\\
\midrule
Greedy & 15.62 & 19.46 & $1.25\times$\\
Sampling & 14.39 & 17.62 & $1.23\times$\\
\bottomrule
\end{tabular}
\end{table}

Table~\ref{tab:sampling} shows that both policies benefit from the two modules: decode throughput rises by 24.5\% with greedy selection and 22.5\% with sampling. Mean request latency falls by about 15\% in both cases.

\subsection{Recurrent Depth}
\label{sec:recurrent-depth}
Figure~\ref{fig:decoder-generality} evaluates CopyLoop at different target depths on OnePlus~15. Each pair uses the same recurrent depth for LOON-Base and LOON. Across two, four, and eight rounds, LOON improves decode throughput by $1.27$--$1.33\times$ and request speed by $1.21$--$1.28\times$.

\subsection{Context-Length Sensitivity}
\label{sec:context-sensitivity}
On Xiaomi~14, natural greedy decoding gains $1.09\times$, $1.21\times$, $1.53\times$, and $1.98\times$ at input lengths of 446, 992, 2,016, and 4,064 tokens, respectively. At 4,064 tokens, throughput rises from 3.47 to 6.89 tokens/s and request latency falls from 39.58 to 30.42 seconds. LOON-Base and LOON produce identical outputs at every tested length. Figure~\ref{fig:context-sensitivity} gives the corresponding TTFT, decode, and request measurements. Across the tested lengths, LOON delivers larger decode speedups at longer contexts.

\subsection{Batch Size and Active Rounds}

Figure~\ref{fig:profile-batch-composition} varies batch size and the number of active rounds. With eight ready rows and a 2,048-token history, spreading the rows across four rounds instead of one leaves projection time near 40.8\,ms in the baseline but raises attention time from 34.9 to 133.0\,ms. Rows in different rounds share projection weights but attend to distinct histories.

With StepPack and RoundKV enabled, projection time remains near 31.5\,ms, while attention takes 13.6\,ms for one active round and 35.9\,ms for four. The resulting invocation speedup grows from $1.43\times$ to $2.17\times$ at the same batch size.

\subsection{Device Costs}
\begin{figure}[!htb]
\centering
\includegraphics[width=\columnwidth]{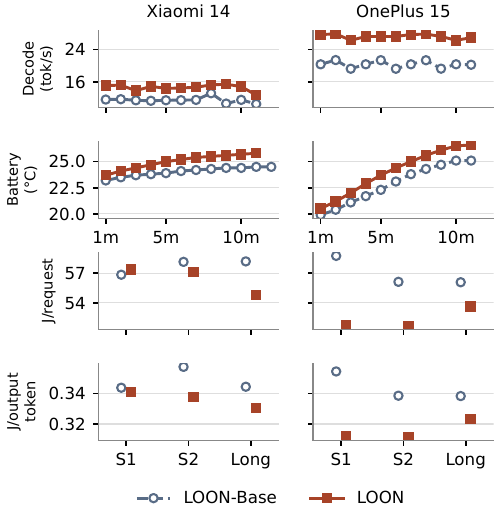}
\caption{Continuous decoding on two phones. The traces show throughput and battery temperature by minute. The points give estimated whole-handset energy in two short runs (S1, S2) and one long run.}
\label{fig:sustained-energy}
\end{figure}

Figure~\ref{fig:sustained-energy} tracks throughput, temperature, and estimated energy over ten minutes of decoding. LOON sustains 14.72 tokens/s on Xiaomi~14 and 27.21 on OnePlus~15, up from 11.11 and 20.32 with LOON-Base. Energy per request falls from 58.19 to 54.80\,J and from 56.08 to 53.60\,J, respectively.

\section{Related Work}
\label{sec:related-work}
\subsection{Looped Models and Cross-Round Self-Speculation}
Looped models separate parameter capacity from executed depth. Ouro repeatedly applies a shared stack and exposes intermediate-round readouts~\cite{ouro}; recurrent-depth models place a shared core between prelude and coda layers~\cite{raven}. These architectures make shallow recurrent states available as proposals for deeper execution.

Speculative decoding accelerates generation by verifying candidate continuations in parallel~\cite{specdecode}. Self-speculative methods obtain candidates from the target model: Draft \& Verify skips layers during drafting~\cite{draftverify}, and LayerSkip trains early exits and reuses intermediate activations when completing verification~\cite{layerskip}. For looped models, WaveFront and LoopSpec pipeline tokens at different recurrent depths, exposing shared-weight computation across rounds~\cite{wavefront,loopspec}. LoopSpec additionally develops selective deeper proposals and proposal-depth analysis. CopyLoop extends a predicted token with a continuation copied from matching context, screens it at shallow depth, and advances surviving tokens through the recurrent stack~\cite{copyloop,promptlookup}.

\subsection{Mobile NPU Execution and Speculative Acceleration}
On devices where the target model exceeds available memory, EdgeLLM keeps a smaller drafter resident and prioritizes candidate branches by their estimated acceptance probability to amortize target-model verification~\cite{edgellm}. MemSpec studies a different scheduling decision on a Jetson Orin Nano: it predicts which draft model will be effective and accounts for the cost of bringing it into memory~\cite{memspec}.

Fast on-device LLM inference with NPUs establishes an execution path for accelerating mobile prefilling~\cite{llmnpu}. DroidPrefill shifts more of a GUI agent's inference workload to NPU prefill, reducing the number of tokens it generates autoregressively~\cite{droidprefill}. The NPU-coordinated speculative decoding system overlaps decoding-graph loading with chunked prefill and adapts speculation to improve generation utilization for mobile RAG~\cite{sdnpu}. ShadowNPU combines sparse attention with graph bucketing and head-wise heterogeneous execution~\cite{shadownpu}. Cross-layer measurements characterize how framework choices, memory behavior, and compute capabilities affect mobile LLM performance~\cite{npuready}.

PowerInfer-2 divides matrices into neuron clusters, assigns dense clusters to the NPU and sparse clusters to the CPU, and overlaps storage reads with computation~\cite{powerinfer2}. MobileQuant quantizes both weights and activations for execution on mobile integer accelerators~\cite{tan-etal-2024-mobilequant}. At the kernel level, Hao et al. exploit mobile NPU matrix capacity for parallel test-time scaling using hardware-aware tile quantization and LUT-based operations~\cite{nputts}; their operator library integrates Hexagon execution with llama.cpp~\cite{htpops,llamacpp}. BigMoMo uses speculative verification windows to improve expert-weight reuse, organize flash accesses, and overlap transfers with NPU computation for mobile MoE inference~\cite{bigmomo}. These systems show the value of shaping parallel work around the hardware's data-movement and execution costs.

\section{Conclusion}
We presented LOON, an inference system that accelerates cross-round self-speculative decoding for looped language models on mobile NPUs. Its training-free design batches projections by step, groups attention by round, and checks selected candidates early. Across 27 configurations spanning three phones, three models, and three benchmarks, LOON achieves $1.31\times$--$3.94\times$ the decode throughput of the fastest competing baseline under the same speculative strategy. We observe no statistically significant loss in task accuracy, and estimated whole-phone energy per request falls by 4.4\%--5.8\% relative to LOON-Base in sustained decoding.

\bibliographystyle{ACM-Reference-Format}
\bibliography{LooPUN}
\clearpage
\appendix
\onecolumn
\section{Speculative Candidate Lifetimes}
Figure~\ref{fig:profile-candidate-lifetimes} follows four-round CopyLoop with Ouro-1.4B on Xiaomi~17. Both configurations enable StepPack and RoundKV. The final round confirms five revisions and restores the original draft once. Two revised drafts have no final-round prediction from the same parent. All eight single-correction ablations reproduce the full run's output tokens. Across the full request, enabling TileCheck reduces decode steps from 116 to 109 and token-rounds spent on discarded candidates from 656 to 573.
\begin{center}
\includegraphics[width=\columnwidth]{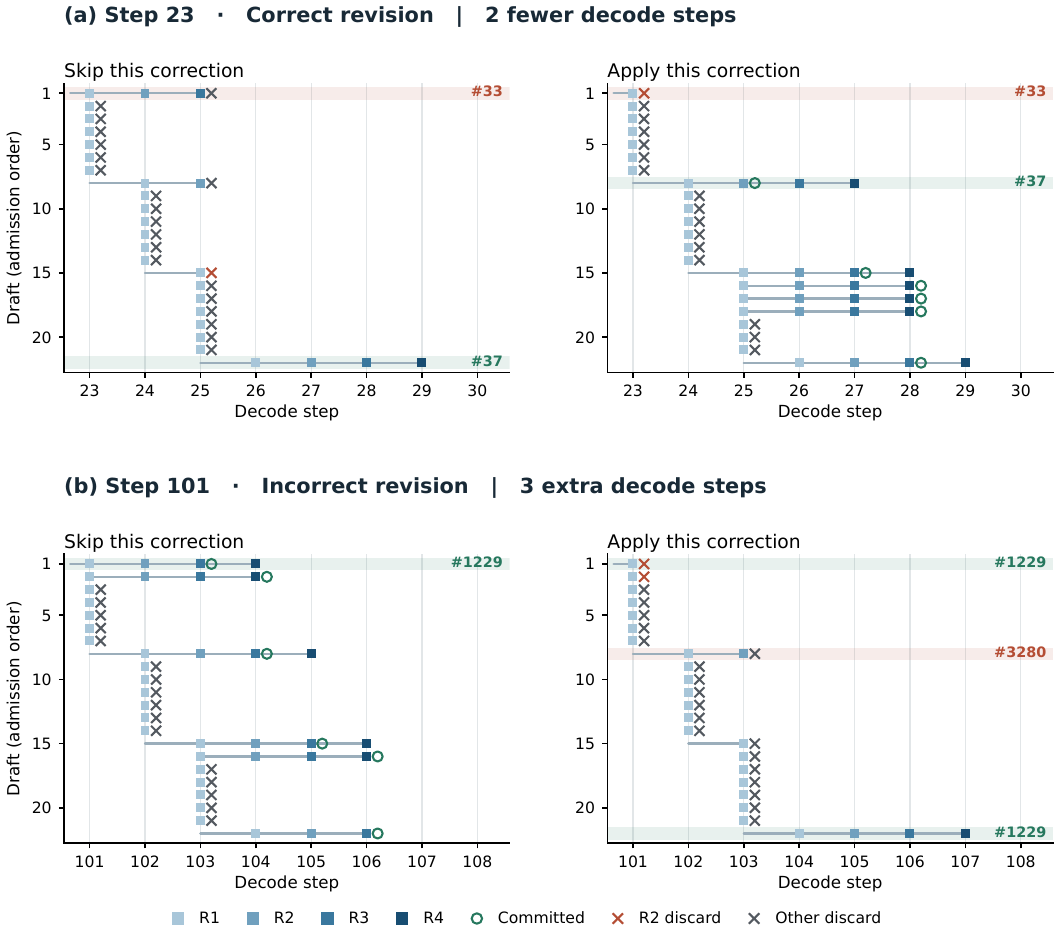}
\captionof{figure}{Draft lifetimes around two TileCheck corrections on GSM8K request \texttt{gsm-468}. Each row follows one candidate. Shading highlights candidates at the revised position: green matches the parent's final prediction and red differs. (a) Token \#37 starts at step 24 with the correction and at step 26 without it. (b) The correction discards \#1229, which the final round later restores.}
\label{fig:profile-candidate-lifetimes}
\end{center}
\clearpage
\section{Decode Batch Size and Active Rounds}
For each four-round LOON decode step on Xiaomi~17, we count the ready backbone rows and the rounds they occupy. We run three models on the same 12 prompts: four GSM8K, four MBPP, and one from each of four BBH subtasks. The 36 requests yield 3,789 steps. The most common shape, ten rows across four rounds, accounts for 444 steps. At the same width, 106 steps span three rounds and 24 span two.
\begin{center}
\includegraphics[width=\columnwidth]{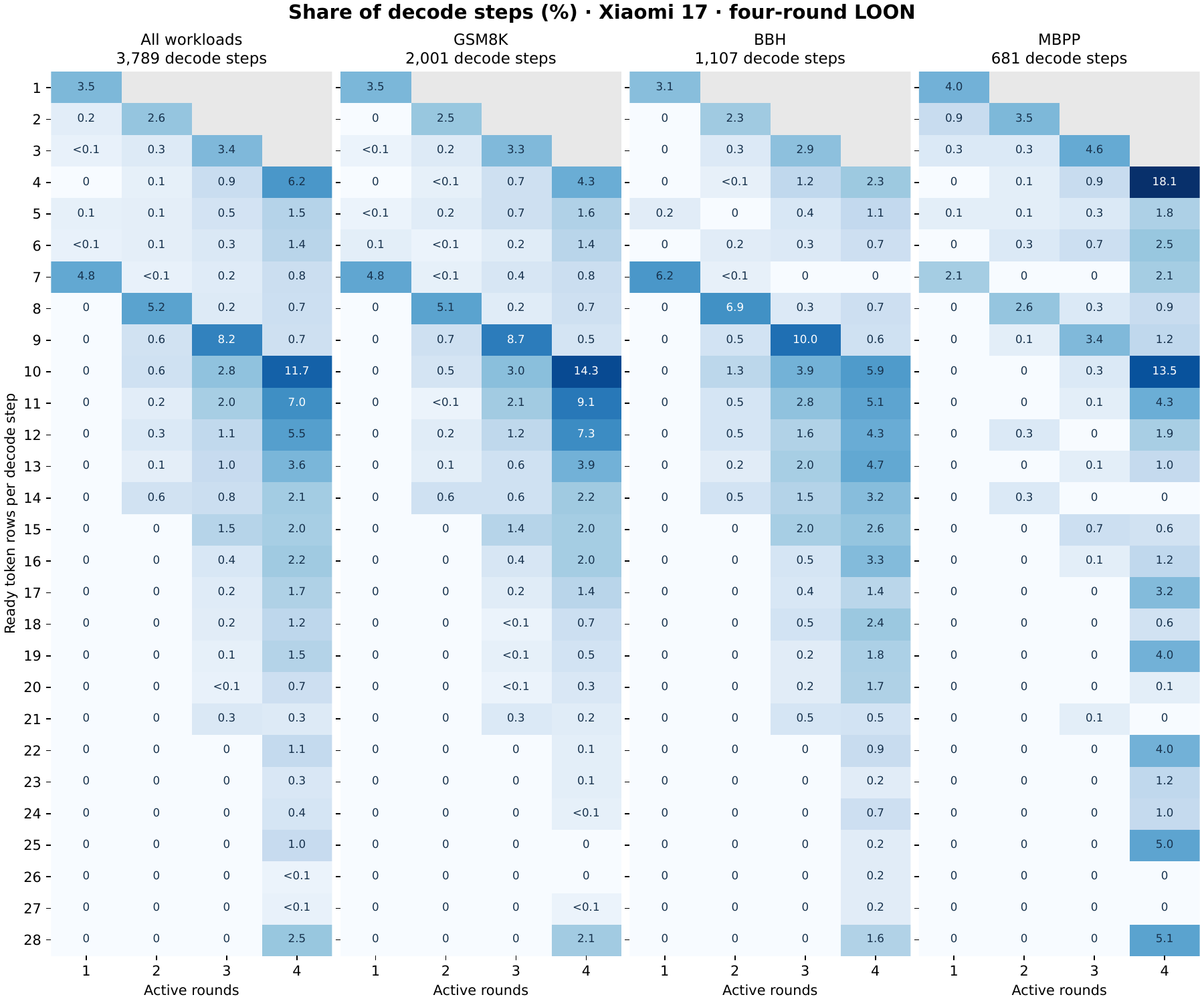}
\captionof{figure}{Joint distribution of ready rows and active rounds. Each cell gives the percentage of decode steps in its panel.}
\label{fig:real-workload-shapes}
\end{center}

\end{document}